\pdfoutput=1
\ifdefined\XeTeXversion\pdfoutput=0\fi
\documentclass[10pt, letterpaper]{article}

\usepackage[T1]{fontenc}
\usepackage[top=0.72in, bottom=0.74in, left=0.87in, right=0.87in]{geometry}
\usepackage{microtype}
\usepackage{amsmath, amssymb, mathtools}
\usepackage{graphicx}
\usepackage{flafter}
\usepackage{placeins}
\usepackage{booktabs}
\usepackage{array}
\usepackage{braket}
\usepackage{enumitem}
\usepackage{titlesec}
\usepackage{tocloft}
\usepackage[font=footnotesize, labelfont=bf, margin=0.10in]{caption}
\usepackage[numbers, sort&compress]{natbib}
\usepackage[dvipsnames]{xcolor}
\usepackage[colorlinks=true, linkcolor=MidnightBlue, citecolor=MidnightBlue, urlcolor=MidnightBlue, pdftitle={Fundamental Limits and Calibration-Free Spacetime Geometry of Gravitating Quantum Clocks}, pdfauthor={Dillon Berger}]{hyperref}

\AtBeginDocument{%
  \setlength{\abovedisplayskip}{6.0pt plus 1.6pt minus 1.2pt}%
  \setlength{\belowdisplayskip}{6.0pt plus 1.6pt minus 1.2pt}%
  \setlength{\abovedisplayshortskip}{3.8pt plus 1.0pt minus 1.0pt}%
  \setlength{\belowdisplayshortskip}{3.8pt plus 1.0pt minus 1.0pt}%
}

\titleformat{\section}{\large\bfseries}{\thesection}{0.7em}{}
\titlespacing*{\section}{0pt}{0.88em}{0.28em}
\titleformat{\subsection}{\normalsize\bfseries}{\thesubsection}{0.6em}{}
\titlespacing*{\subsection}{0pt}{0.68em}{0.20em}

\newcommand{\Ord}{\mathcal{O}}
\newcommand{\Var}{\operatorname{Var}}

\title{\Large\bfseries Fundamental Limits and Calibration-Free Spacetime Geometry\\of Gravitating Quantum Clocks}

\author{\normalsize Dillon Berger\thanks{Ph.D., University of California, Irvine. Email: \texttt{dillonberger9@gmail.com}.}}

\date{\vspace{-1.4em}}

\begin{document}
\setcounter{footnote}{1}
\maketitle

\begin{abstract}
A ticking quantum clock in a closed universe must superpose energies and masses, binding fundamental timing limits to calibration-free spacetime geometry. At distance $r$ over $T$, clocks obey the root-mean-square floor $\delta t_{\mathrm{tot}} \ge \ell_P\sqrt{T/r}$ for Planck length $\ell_P$. Gaussian ensembles bound visibility by $V_{\max}(r) = \exp[-G\Delta E_S^2 T/(2r)]$ (Newton's constant $G$, $\hbar = c = 1$) for probe energy gap $\Delta E_S$, which periodic combs beat at one frequency. Entangling concentric shells at $R_1 < R_2$ cancels interior redshift in exact General Relativity and suppresses it to a zero-point plateau with quantized radii, exporting decoherence outside $R_2$. Compact clocks obey $\delta t \gtrsim (\ell_P^2 T)^{1/3}$ from center-of-mass spreading and horizon collapse. Under smooth dial warps, static couplings contrast conformal blindness of the conformally coupled 3D (Yamabe) Laplacian with fixed-horizon mass. Moving clocks recover Lorentzian signature, Kerr frame-dragging, and all ten Weyl components. In continuum quantum field cavities, finite-width walls cure ultraviolet boundary noise, while open-diamond leakage and reflecting-wall discretization forbid flat-space finite-entropy Type $\mathrm{II}_1$ algebras. Gravity turns a constant energy shift into a multiplicative redshift rescaling of other clocks.
\end{abstract}

\vspace{0.26em}
\noindent\rule{\textwidth}{0.4pt}
\vspace{-0.85em}
\tableofcontents
\vspace{0.34em}
\noindent\rule{\textwidth}{0.4pt}
\vspace{0.26em}

\section{Introduction}
\label{sec:intro}

Any clock keeping time inside a closed universe faces a built-in conflict between quantum mechanics and General Relativity. A system in one energy eigenstate never changes, so resolving time to precision $\delta t$ demands an internal energy spread $\sigma_E \ge 1/(2\delta t)$~\cite{MandelstamTamm:1945}. By mass-energy equivalence ($E = m$), that spread is also a spread in gravitational mass. Under one timeless total-energy constraint $\hat{C}\ket{\Psi} = 0$ on the universe's state $\ket{\Psi}$, every ticking clock pulls with an uncertain potential and entangles with everything it times~\cite{Zych:2011,Pikovski:2015,CastroRuiz:2017,CastroRuiz:2020}.

Relational quantum dynamics turns this universal coupling into one guiding question~\cite{Page:1983uc,Giacomini:2019,SmithAhmadi:2019,SmithAhmadi:2020,Hohn:2021,Witten:2022,CLPW:2023,CPW:2023,Witten:2024,DeVuyst:2025}. Under $\hat{C}\ket{\Psi} = 0$, what timing limits does gravitational back-reaction forbid us from beating, and what spacetime geometry does it force us to see when every watch dial is sabotaged?

After setting up the gravitational clock constraint in Section~\ref{sec:model}, Section~\ref{sec:vise} separates a fixed-radius timing floor from concentric-shell shielding and shows why compactness still enforces the Salecker-Wigner bound $\delta t \gtrsim (\ell_P^2 T)^{1/3}$. Sections~\ref{sec:conformal} and~\ref{sec:moving} invert that indestructible pairwise coupling to strip away arbitrary smooth dial warps, uncovering 4D horizon mass, Lorentzian signature, Kerr spin, and all ten Weyl components. Section~\ref{sec:fields} then tests both mechanisms in continuum quantum fields and gravitationally dressed operator algebras (crossed products).

We work in natural units ($\hbar = c = 1$, $G = \ell_P^2 = t_P^2 = M_P^{-2}$), restoring $1/c^2$ in Section~\ref{sec:moving} and SI units in Table~\ref{tab:quantum_floors}.

\section{Physical Clocks as Mass Superpositions}
\label{sec:model}

A single elementary particle at rest cannot keep time. An electron in a mass eigenstate $m_e$ picks up only an unobservable global phase $e^{-im_e t}$, while a photon rides a null ray ($ds^2 = 0$) with zero proper time. Any localized clock must therefore superpose total energies $E$ above its rest mass. Tracking duration $T$ at resolution $\delta t$ requires at least $d \gtrsim T/\delta t$ distinguishable states and finite energy spread, governed by quantum speed limits~\cite{MandelstamTamm:1945,MargolusLevitin:1998,Lloyd:2000} and thermodynamic costs~\cite{Erker:2017,Woods:2019}.

Two facts about quantum clocks should stay separate. Because physical Hamiltonians are bounded below ($E \ge 0$), Pauli's theorem~\cite{Pauli:1933} rules out a self-adjoint time operator (equivalently, a covariant projection-valued measure, PVM) conjugate to $\hat{H}$. A covariant time positive operator-valued measure (POVM) bypasses that obstruction by using overlapping pointer states that shift rigidly under $e^{-i\hat{H}\Delta t}$, yielding unbiased readings on half-bounded spectra~\cite{BraunsteinCavesMilburn:1996,Hohn:2021}. Finite timing blur comes instead from finite energy spread $\sigma_E < \infty$ via $\delta t \ge 1/(2\sigma_E)$.

By $E = m$, every ticking clock is also a superposition of gravitational masses ($\sigma_m = \sigma_E$). Following Refs.~\cite{CastroRuiz:2017,CastroRuiz:2020,SmithAhmadi:2019,SmithAhmadi:2020,Danielson:2022}, picture $N$ static clocks separated by distances $r_{ij}$ inside a closed universe. Each pair shares Newtonian binding energy $-\kappa_{ij}\hat{H}_i\hat{H}_j$ with $\kappa_{ij} = G/r_{ij}$, satisfying one timeless Page-Wootters constraint~\cite{Page:1983uc}.
\begin{equation}
  \hat{C}\ket{\Psi} = \left(\sum_{i=1}^N \hat{H}_i - \sum_{1 \le i < j \le N} \kappa_{ij}\hat{H}_i\hat{H}_j - E_{\mathrm{tot}}\right)\ket{\Psi} = 0.
  \label{eq:constraint}
\end{equation}
Choosing Clock~$N$ as reference watch and solving $\hat{C} = 0$ for its energy gives
\begin{equation}
  E_N(E_1,\dots,E_{N-1}) = \frac{E_{\mathrm{tot}} - \sum_{i=1}^{N-1} E_i + \sum_{1 \le i < j \le N-1}\kappa_{ij} E_i E_j}{1 - \sum_{i=1}^{N-1}\kappa_{iN} E_i}.
  \label{eq:EN_static}
\end{equation}
We work in the semiclassical covariant-POVM regime where each clock's mean energy sits far above its width ($E_{i,0} \gg \sigma_i$) and gravitational redshift stays weak ($\sum_{i<N}\kappa_{iN} E_i \ll 1$). Enforcing $\hat{C} = 0$ via the projector $\delta(\hat{C})$ introduces a constraint Jacobian $|\partial C/\partial E_N|^{-1} = 1 + \Ord(\kappa)$, which reweights clock~$j$'s energy probability density $p(E_j)$ only at $\Ord(\kappa)$. Projecting $\ket{\Psi}$ onto Clock~$N$ reading $t_N$ via $\braket{t_N | E_N} = e^{+i E_N t_N}/\sqrt{2\pi}$ turns $-E_N$ into the effective Hamiltonian for the remaining clocks. Expanding Eq.~\eqref{eq:EN_static} to $\Ord(\kappa)$ induces an effective pairwise interaction $-\Gamma^{(N)}_{ij} E_i E_j$ in $-E_N$ for distinct clocks $i \ne j$ ($i, j < N$).
\begin{equation}
  \Gamma^{(N)}_{ij} = \left.\frac{\partial^2 E_N}{\partial E_i \partial E_j}\right|_{\Ord(\kappa)} = \kappa_{ij} - \kappa_{iN} - \kappa_{jN} \qquad (i \ne j).
  \label{eq:Gamma_lin}
\end{equation}

Now prepare a two-level probe~$i$ in $\frac{1}{\sqrt{2}}(\ket{0} + \ket{\Delta E_i})$ and clock~$j$ in a Gaussian packet of width $\sigma_j$, giving spread $\delta t_j = 1/(2\sigma_j)$. Because the probe's upper state weighs more than its lower state, it redshifts clock~$j$ differently and entangles the pair over duration $t_N$. Tracing out clock~$j$'s energy averages $e^{+i\Gamma^{(N)}_{ij}\Delta E_i E_j t_N}$, damping the probe's interference fringe visibility $V(t_N) = 2|\rho_{01}(t_N)|$.
\begin{equation}
  V_{\mathrm{grav}}(t_N) = \left|\int dE_j\,p(E_j)\,e^{+i \Gamma^{(N)}_{ij}\,\Delta E_i\,E_j\,t_N}\right|
  = \exp\!\left(-\frac{1}{2}\big(\Gamma^{(N)}_{ij}\,\Delta E_i\,\sigma_j\,t_N\big)^2\right).
  \label{eq:V_grav}
\end{equation}
Even in empty vacuum, gravity turns a clock's energy spread into dephasing~\cite{Zych:2011,Pikovski:2015,CastroRuiz:2017}. This tension raises our first question: can any clock state or spatial geometry break this gravitational dephasing trade-off?

\section{What Sets the Gravitational Limit on Time?}
\label{sec:vise}

Surround a two-level probe~$S$ of energy gap $\Delta E_S$ at the origin with $K$ spherical clock shells of Hamiltonians $H_m$ at radii $r_m$. Placing the reference watch far outside the shells ($\kappa_{SN}, \kappa_{mN} \to 0$) reduces probe-shell coupling to the shells' Newtonian potential $\Phi(0)$, and we omit operator hats on $H_m$ until radii are quantized. Total tick energy and potential at radius~$r$ control the experiment.
\begin{equation}
  H_{\mathrm{tick}} = \sum_{m=1}^K H_m,
  \qquad
  \Phi(r) = -G\sum_{m=1}^K \frac{H_m}{\max(r, r_m)}.
  \label{eq:shell_ops}
\end{equation}
Too narrow an energy spread blurs readout timing, while too wide a spread shakes probe redshift over duration~$T$. Escaping this trade-off requires varying $H_{\mathrm{tick}}$ while holding $\Phi(0)$ fixed across clock branches, which succeeds only if the linear map $(H_1, \dots, H_K) \mapsto (H_{\mathrm{tick}}, \Phi(0))$ has rank two.

\subsection{Fixed-Radius No-Go and Non-Gaussian Bounds}
\label{sec:nogo}

Put all $K$ clocks at one radius $r_m = r$, regardless of squeezing or entanglement. Equation~\eqref{eq:shell_ops} drops to rank one: $\Phi_S \equiv \Phi(0) = -\kappa H_{\mathrm{tick}}$ with $\kappa = G/r$. Shrinking intrinsic blur $\delta t_{\mathrm{ens}} \ge 1/(2\Delta H_{\mathrm{tick}})$~\cite{MandelstamTamm:1945} ($\Delta H_{\mathrm{tick}} \equiv \sqrt{\Var(H_{\mathrm{tick}})}$) amplifies redshift jitter $\delta t_{\mathrm{grav}} = \kappa T\,\Delta H_{\mathrm{tick}}$ by the same factor. Two distinct bounds follow.

\begin{figure}[t]
  \centering
  \includegraphics[width=0.95\textwidth]{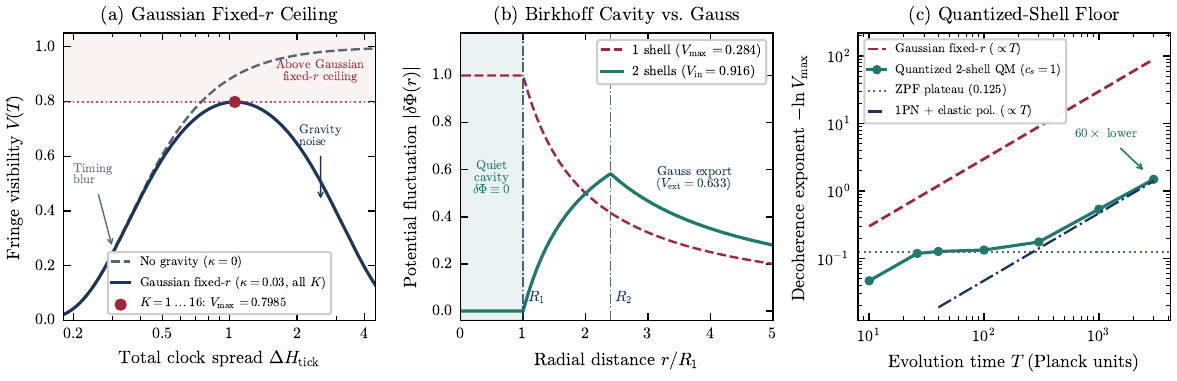}
  \caption{(a) Fixed-$r$ Gaussian ceiling ($V_{\max} = 0.7985$ for all $K$ at $\kappa T = 0.45, \Delta E_S = 1$). (b) Two-shell cavity ($R_1 < R_2$): entangled shells set $\delta\Phi = 0$ inside $R_1$ ($V_{\mathrm{grav}} = 1.000$) and export decoherence outside $R_2$ ($V_{\mathrm{ext}} = 0.633$). (c) Oscillator-basis Hilbert-space run ($G = 1, \Delta E_S = 1, R_1 = 16.67, R_2 = 40, c_s = 1, \lambda = 4.5, \kappa_{\mathrm{el}} = 1/2$; Section~\ref{sec:shells}): visibility loss $-\ln V_{\max}$ hits a zero-point fluctuation (ZPF) plateau ($0.125$) before crossing onto first post-Newtonian (1PN) plus elastic polarization, $60\times$ below fixed-$r$ at $T = 3000$.}
  \label{fig:vise_shell}
\end{figure}

\begin{enumerate}[itemsep=1.4pt, topsep=1.8pt]
  \item \textbf{Unconditional root-mean-square (RMS) timing floor:} Quadrature addition and the arithmetic-geometric mean (AM-GM) inequality eliminate $K$ and the clock state.
  \begin{equation}
    \delta t_{\mathrm{tot}}^2 = \delta t_{\mathrm{ens}}^2 + \delta t_{\mathrm{grav}}^2
    \ge \frac{1}{4\Var(H_{\mathrm{tick}})} + (\kappa T)^2\Var(H_{\mathrm{tick}})
    \ge \frac{G T}{r}.
    \label{eq:rms_nogo}
  \end{equation}
  Every $K$-clock state at radius~$r$, whether Gaussian, Greenberger-Horne-Zeilinger (GHZ), Laplace, or periodic, obeys $\delta t_{\mathrm{tot}} \ge \ell_P\sqrt{T/r}$. Both errors balance at $\Var^*(H_{\mathrm{tick}}) = (2\kappa T)^{-1}$ with optimal intrinsic spread $\delta t_{\min}^{(1)}(r) = \ell_P\sqrt{T/(2r)}$.

  \item \textbf{Gaussian visibility ceiling:} Averaging the probe's oscillation over finite readout-time uncertainty $\delta t_{\mathrm{ens}}$ reduces fringe contrast by $V_{\mathrm{time}} = \exp(-\frac{1}{2}\Delta E_S^2 \delta t_{\mathrm{ens}}^2)$. For Gaussian ensembles or small phases $G\Delta E_S^2 T/r \ll 1$, multiplying $V_{\mathrm{time}}$ by Eq.~\eqref{eq:V_grav} caps total visibility $V_{\mathrm{tot}} = V_{\mathrm{time}} V_{\mathrm{grav}}$.
  \begin{equation}
    V_{\mathrm{tot}}(T) \le \exp\!\left(-\frac{\Delta E_S^2}{8\Var(H_{\mathrm{tick}})} - \frac{1}{2}(\kappa\Delta E_S T)^2 \Var(H_{\mathrm{tick}})\right)
    \le V_{\max}(r) \equiv \exp\!\left(-\frac{G\,\Delta E_S^2\,T}{2r}\right).
    \label{eq:Vmax_nogo}
  \end{equation}
  Direct integration across $K = 1\dots 16$ at $\kappa T = 0.45$ and $\Delta E_S = 1$ collapses onto Eq.~\eqref{eq:Vmax_nogo} to 10 digits ($V_{\max} = 0.7985$ at $\Delta H_{\mathrm{tick}}^* = 1.054$, Fig.~\ref{fig:vise_shell}a).
\end{enumerate}

At larger gravitational phase $\varphi_G \equiv G\Delta E_S^2 T/r$, non-Gaussian states like Laplace ensembles, minimum-phase-uncertainty Harper states, or Gottesman-Kitaev-Preskill (GKP) combs can exceed Eq.~\eqref{eq:Vmax_nogo} at one probe frequency $\Delta E_S$. Even when a periodic comb aligns gravitational phases modulo $2\pi$ to restore single-frequency fringe contrast, every fixed-radius state still obeys the unconditional RMS floor~\eqref{eq:rms_nogo}. Explicit Laplace, Harper, GKP, and Hawking Page-time bounds appear in Appendix~\ref{app:shells}. For causal separations $r \le T$, Eq.~\eqref{eq:Vmax_nogo} enforces $1 - V_{\max} \gtrsim (\Delta E_S/M_P)^2$, saturating at $r \sim T$. Setting $r \sim \delta t$ recovers Salecker-Wigner scaling $\delta t_{\min} \sim (\ell_P^2 T)^{1/3}$~\cite{Salecker:1958,Ng:1994,Lloyd:2000}.

\subsection{Concentric-Shell Shielding in GR and Quantum Mechanics}
\label{sec:shells}

\begin{figure}[t]
  \centering
  \includegraphics[width=0.95\textwidth]{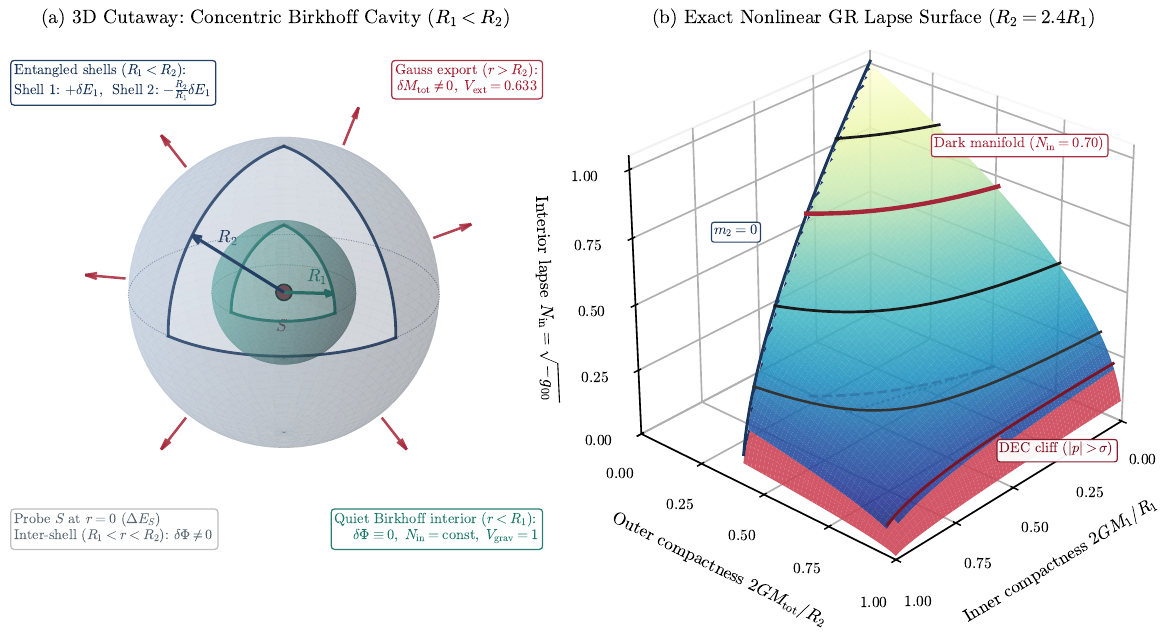}
  \caption{(a) Cutaway of the concentric two-shell cavity ($R_1 < R_2$) with Birkhoff-shielded interior ($\delta\Phi = 0, V_{\mathrm{grav}} = 1$) and exterior Gauss-law decoherence export ($r > R_2, V_{\mathrm{ext}} = 0.633$). (b) Exact Israel GR lapse $N_{\mathrm{in}}(2GM_1/R_1, 2GM_{\mathrm{tot}}/R_2)$ for $R_2 = 2.4 R_1$: horizontal contours mark constant-lapse dark manifolds ($N_{\mathrm{in}} = 0.70$ highlighted), and the crimson strip marks the static Dominant Energy Condition (DEC) boundary.}
  \label{fig:3d_shells}
\end{figure}

Two concentric hollow shells at radii $R_1 < R_2$ lift Eq.~\eqref{eq:shell_ops} to rank two.
\begin{equation}
  H_{\mathrm{tick}} = H_1 + H_2,
  \qquad
  \Phi_S = -G\left(\frac{H_1}{R_1} + \frac{H_2}{R_2}\right).
  \label{eq:two_radii}
\end{equation}
Picture two Russian dolls enclosing probe~$S$. Because shell~$1$ sits deeper in the gravitational well, opposite shifts $\delta E_2 = -(R_2/R_1)\delta E_1$ freeze the interior potential across every branch ($\delta\Phi = 0$ for $r < R_1$), creating a redshift-silent \emph{dark clock}. Interior gravitational visibility jumps to $V_{\mathrm{grav}} = 1.000000$ with probe entanglement entropy $S(\rho_S) < 10^{-15}$, while $\delta E_{\mathrm{tick}} = (1 - R_2/R_1)\delta E_1 \ne 0$ keeps the clock ticking (Figs.~\ref{fig:vise_shell}b,~\ref{fig:3d_shells}a).

Outside $R_2$, Gauss's law still sees $\delta E_1 + \delta E_2 \ne 0$, damping an exterior probe to $V_{\mathrm{ext}} = 0.6326$. Table~\ref{tab:dark_clock} contrasts this two-shell dark clock against a single clock at $R_1$ using tick spread $\sigma_{E,\mathrm{tick}} \equiv \Delta H_{\mathrm{tick}}$ and optimal spread $\sigma^* \equiv \Delta H_{\mathrm{tick}}^*$. Gravitational decoherence can be expelled locally from a cavity, never erased globally.

\begin{table}[t]
\centering
\small
\begin{tabular}{@{}lccccc@{}}
\toprule
Clock Architecture & $\sigma_{E,\mathrm{tick}}$ & Int.\ $V_{\mathrm{grav}}$ & Int.\ $S(\rho_S)$ & Total $V_{\mathrm{tot}}$ & Ext.\ $V_{\mathrm{ext}}$ \\
\midrule
Single clock at $R_1$ (optimal $\sigma^*$) & $0.446$ & $0.5334$ & $0.5432$ & $0.2845$ & $0.938$ \\
Single clock at $R_1$ (matched spread) & $1.196$ & $0.0109$ & $0.6931$ & $0.0100$ & $0.6326$ \\
Entangled two-radius dark clock (shells 1, 2) & $1.196$ & $1.000000$ & $< 10^{-15}$ & $0.9164$ & $0.6326$ \\
\bottomrule
\end{tabular}
\caption{Fixed-$r$ ceiling versus entangled two-radius dark clock for probe~$S$, clock shells $(1, 2)$, and distant reference watch~$N$ ($E_{\mathrm{tot}}=35, T=40, \Delta E_S=1$; Row~1 evaluates the AM-GM optimum at $\kappa_{\mathrm{eff}} \equiv |\partial^2 E_N/(\partial E_S\partial E_1)| = 0.0629$ on the nonlinear constraint at $E_{\mathrm{tot}}=35$; coupling matrix in Appendix~\ref{app:shells}).}
\label{tab:dark_clock}
\end{table}

\paragraph{Exact Israel thin-shell GR and causal stability.}
This cancellation holds in full nonlinear General Relativity. Gluing flat space inside $R_1$ to Schwarzschild exteriors of masses $M_1$ ($R_1 < r < R_2$) and $M_{\mathrm{tot}}$ ($r > R_2$) via the Israel junction conditions~\cite{Israel:1966} fixes the squared interior lapse.
\begin{equation}
  -g_{00}\big|_{r < R_1} = N_{\mathrm{in}}^2 = \frac{1 - 2GM_1/R_1}{1 - 2GM_1/R_2}\left(1 - \frac{2GM_{\mathrm{tot}}}{R_2}\right).
  \label{eq:israel_lapse}
\end{equation}
Constant-$N_{\mathrm{in}}$ contours trace a nonlinear \emph{dark manifold} freezing the interior metric to all orders in $G$ (Fig.~\ref{fig:3d_shells}b). Positive shell surface energy density $\Sigma_a \ge 0$ and horizon avoidance cap the tick bandwidth $\Delta M_{\mathrm{tot}}$ at $(R_2 - R_1)/(2G)$. Static Dominant Energy Condition (DEC) bounds on tangential surface pressure $|p_a| \le \Sigma_a$ restrict $N_{\mathrm{in}} \ge 1/5$ ($96\%$
of bandwidth).

Causal radial stability for shell sound speed $c_s$, obeying $c_s^2 = dp/d\Sigma \le 1$, is stricter and requires $N_{\mathrm{in}} \ge 0.3953$, keeping $84.4\%$
of bandwidth. Shielding also survives around a central black hole inside the cavity when shell energies track the curved-space constant-lapse manifold rather than the Newtonian slope $R_2/R_1$ (Appendix~\ref{app:shells}).

\paragraph{Quantized shell radii $[\hat{R}_a, \hat{P}_b] = i\delta_{ab}$.}
Classical General Relativity treats each shell as infinitely stiff at a sharp radius, so we next promote both shell radii to quantum degrees of freedom. Under the canonical GR thin-shell Hamiltonian~\cite{FLW:1997}, the interior redshift operator becomes
\begin{equation}
  \hat{\Phi}_{\mathrm{in}} = -G\sum_{a=1}^2 \left[\frac{\hat{m}_a(\hat{R}_a)}{\hat{R}_a} + \frac{3}{2\hat{m}_{a,0}}\hat{P}_a\frac{1}{\hat{R}_a}\hat{P}_a + \dots\right].
  \label{eq:quantum_phi}
\end{equation}
Here $\hat{m}_a(\hat{R}_a)$ combines bare mass with elastic breathing energy, while the equilibrium bare-mass operator $\hat{m}_{a,0}$ commutes with $(\hat{R}_a,\hat{P}_a)$ to keep the kinetic term Hermitian. Because radial stress gravitates alongside energy in General Relativity, the active gravitational mass of radial motion lifts the kinetic prefactor from $1/2$ to $3/2$. Full Hilbert-space runs using mass-positivity margin $\lambda \equiv m_{a,0}/\sigma_{E,a}$ confirm shielding at macroscopic $R_1 < R_2$ (Table~\ref{tab:quantum_floors}, Fig.~\ref{fig:vise_shell}c). Even free quantum shells improve on fixed-$r$ loss by a factor scaling as $(R_1/\ell_P)^{2/3}(R_1/T)$.

Causal elasticity ($c_s \le 1$) halts radial spreading by turning each shell's breathing mode into an oscillator of frequency $\omega_a = 2c_s/R_a$ with bounded zero-point width $\Delta R_a \sim (m_a\omega_a)^{-1/2}$. Balancing that bounded redshift jitter against $\delta t_{\mathrm{ens}}$ locks the probe onto a \emph{time-independent zero-point fluctuation (ZPF) plateau}. At $\lambda = 2$, fluid stiffness $\kappa_{\mathrm{el}} = 1/2$, and peak $\sin^2(\omega_a T/2) = 1$, this floor takes the form
\begin{equation}
  -\ln V_{\max}^{\mathrm{ZPF}} = \frac{3}{4\cdot 2^{1/3} c_s^2}\left(\frac{\Delta E_S}{M_P}\right)^{\!2}\left(\frac{\ell_P}{R_2 - R_1}\right)^{\!2/3}.
  \label{eq:zpf_floor}
\end{equation}
This plateau scales as $\lambda^{2/3}$ in general, sitting $31$ orders of magnitude below fixed-$r$ (Table~\ref{tab:quantum_floors}) and over $30$ orders above rigid first post-Newtonian (1PN) redshift on laboratory timescales.

At longer times, the probe's two energy states pull differently on each elastic shell and shift its equilibrium radius according to material stiffness, with $\kappa_{\mathrm{el}} = 1$ for fixed-stiffness solids and $1/2$ for fluid membranes. Because the probe's own energy $\Delta E_S$ drives both this radial polarization and rigid 1PN binding, the residual coupling scales as $G^2\Delta E_S^2$.

For matched materials ($c_{s,1} = c_{s,2} = c_s$), balancing that secular dephasing against $V_{\mathrm{time}}$ via AM-GM past a crossover duration $T_{\mathrm{cross}}$ yields loss $\gamma_{\mathrm{eff}} G^2\Delta E_S^3 T/(2R_1 R_2)$ with $\gamma_{\mathrm{eff}} = \frac{1}{2} + \frac{\kappa_{\mathrm{el}}}{4c_s^2}$. Edge cases with unequal causal sound speeds, massive probes, or entangled shell radii are detailed in Appendix~\ref{app:shells} and yield no parametric escape.

\begin{table}[t]
\centering
\scriptsize
\setlength{\tabcolsep}{2.4pt}
\begin{tabular}{@{}lcccc@{}}
\toprule
Clock Regime & Scaling of $-\ln V_{\max}$ & QM $R_1$ Slope & $1 - V_{\max}$ (SI) & $\delta t_{\min}$ (s) \\
\midrule
Fixed-$r$ single/$K$-clock ceiling & $G\Delta E_S^2 T / (2R_1)$ & $-1.000$ ($-1$) & $1.01\times 10^{-48}$ & $6.60\times 10^{-40}$ \\
2-shell free quantum & $\propto \ell_P^{8/3}\Delta E_S^2 T^2 / R_1^{8/3}$ & $-2.689$ ($-8/3$) & $2.67\times 10^{-63}$ & $2.78\times 10^{-47}$ \\
2-shell ZPF (steel, $c_s=2\times 10^{-5}$) & $\propto c_s^{-2}(\Delta E_S/M_P)^2[\ell_P/(R_2-R_1)]^{2/3}$ & n/a ($-2/3$) & $6.38\times 10^{-71}$ & $4.29\times 10^{-51}$ \\
2-shell causal ZPF ($c_s=1$) & $\propto (\Delta E_S/M_P)^2[\ell_P/(R_2-R_1)]^{2/3}$ & $-0.675$ ($-2/3$) & $2.55\times 10^{-80}$ & $8.59\times 10^{-56}$ \\
2-shell 1PN + pol.\ ($c_s=1,\kappa_{\mathrm{el}}=1$) & $\gamma_{\mathrm{eff}} G^2 \Delta E_S^3 T / (2R_1 R_2)$ & $-2.000$ ($-2$) & $4.99\times 10^{-112}$ & $1.47\times 10^{-71}$ \\
\midrule
Compact isolated ($R_2 \sim \delta t$) & Free center-of-mass spread + $2GM_{\mathrm{tot}} < R_2$ & n/a & \multicolumn{2}{c}{$\delta t \ge (\ell_P^2 T)^{1/3} = 1.43\times 10^{-29}\,\mathrm{s}$} \\
\bottomrule
\end{tabular}
\caption{Clock hierarchy from canonical-GR and Hilbert-space runs ($R_1 = 1\,\mathrm{m}, R_2 = 2\,\mathrm{m}, T = 1\,\mathrm{s}, \Delta E_S = 1\,\mathrm{eV}, \lambda = 2$; theory slopes in parentheses). ZPF rows use fluid Eq.~\eqref{eq:zpf_floor} (solid/Gaussian factors in Appendix~\ref{app:shells}); Row~5 assumes matched $c_s = 1$; $\delta t_{\min}$ is optimal intrinsic spread $\delta t_{\mathrm{ens}}^*$.}
\label{tab:quantum_floors}
\end{table}

\subsection{Why the Salecker-Wigner Bound Still Holds}
\label{sec:sw}

\begin{figure}[t]
  \centering
  \includegraphics[width=0.95\textwidth]{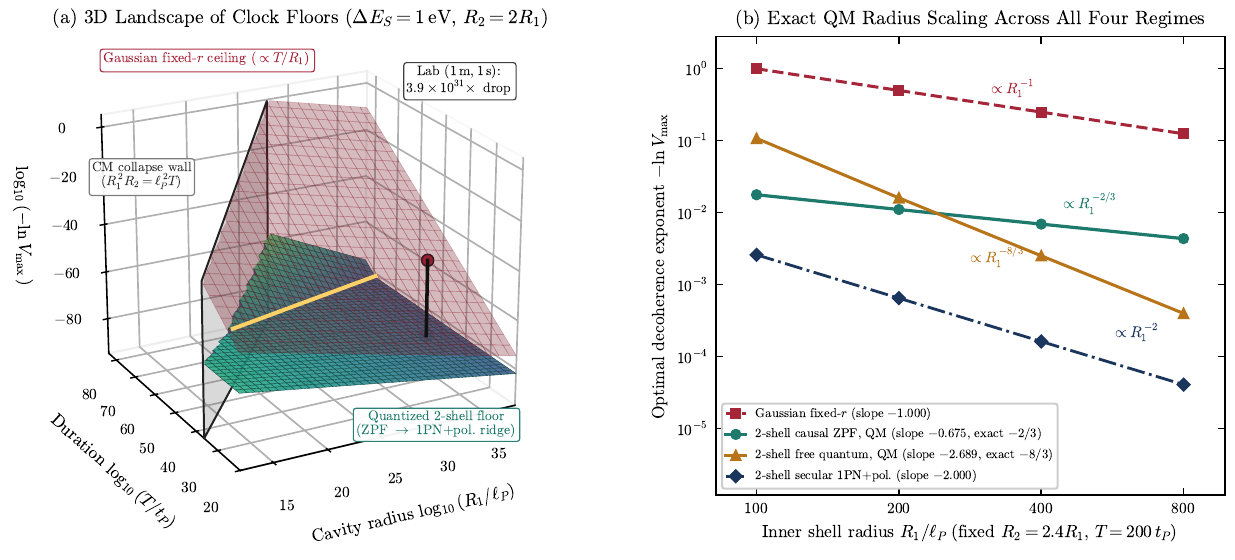}
  \caption{(a) Landscape of $\log_{10}(-\ln V_{\max})$ versus $R_1/\ell_P$ and $T/t_P$ ($\Delta E_S = 1\,\mathrm{eV}, R_2 = 2R_1, c_s = 1$), showing the $3.9\times 10^{31}\times$ drop to the ZPF/1PN floor and the center-of-mass collapse wall $R_1^2 R_2 = \ell_P^2 T$. (b) Full-QM radius slopes across all four regimes ($R_1 \in [100, 800]\,\ell_P, R_2 = 2.4 R_1, T = 200\,t_P$).}
  \label{fig:3d_radii}
\end{figure}

Even with 31 orders of local shielding, a compact isolated cavity ($R_1 < R_2 \sim \delta t$) cannot beat Salecker-Wigner~\cite{Salecker:1958,Ng:1994}. Elasticity binds only \emph{relative} breathing modes. By translation invariance, the overall center of mass spreads freely by $\Delta X_{\mathrm{cm}}(T) \ge \sqrt{T/(2M_{\mathrm{tot}})}$. Keeping the probe inside $R_1$ requires $M_{\mathrm{tot}} \gtrsim T/(2R_1^2)$, while horizon avoidance demands $2G M_{\mathrm{tot}} < R_2$. Combining both forces
\begin{equation}
  R_1^2 R_2 > \ell_P^2 T \quad \Longrightarrow \quad \delta t \gtrsim (\ell_P^2 T)^{1/3}
  \qquad (R_1 < R_2 \sim \delta t).
  \label{eq:sw_restored}
\end{equation}
Local redshift is not what enforces Salecker-Wigner, because Birkhoff shielding removes it even for quantized shells (Fig.~\ref{fig:3d_radii}). Center-of-mass spreading colliding with horizon collapse restores the bound.

Since pairwise gravitational coupling cannot be erased globally, we now invert the problem. Even when every clock dial is arbitrarily warped, what spacetime geometry does that same universal coupling force us to see?

\section{Uncalibrated Static Clocks and 4D Mass Detection}
\label{sec:conformal}

Hand every observer a defective watch whose dial carries an unknown energy offset $\Delta_m$, unknown linear rate $\alpha_m$, and arbitrary smooth nonlinear drift $\beta_m$, a distortion we call a \emph{clock warp}. Every one-body relativistic shift, including time dilation $\gamma_m$, static redshift $N_m$, or one-body frame-dragging, vanishes into that dial. Yet pairwise gravitational couplings in Eq.~\eqref{eq:constraint} still encode geometry.

\subsection{All-Orders Warp Cancellation and Gauge Extraction}
\label{sec:warp_lemma}

We state the warp-cancellation identity once to all orders, covering both static clocks ($\gamma_m = 1, \tilde{\kappa}_{ab} = \kappa_{ab}$) and moving clocks ($\gamma_m > 1$, Section~\ref{sec:moving}). Throughout Sections~\ref{sec:conformal} and~\ref{sec:moving}, hats on $\hat{E}_m$, $\hat{\alpha}^{(0)}_m$, and $\hat{\Gamma}^{(r)}_{ij}$ denote classical miscalibrated dial observables rather than quantum operators.

Each true energy $E_m$ is replaced by an arbitrary smooth dial reading $\hat{E}_m$ around one shared background $\{\hat{E}_{m,0}\}$. Proper-time dilation $d\tau_m = dt/\gamma_m$ redshifts a fixed-worldline clock's internal energy to $E_m/\gamma_m$ in coordinate time~$t$, while first post-Minkowskian (1PM) spin-2 gravity multiplies $(E_i/\gamma_i)(E_j/\gamma_j)$ by $2\gamma_{ij}^2 - 1$ for relative Lorentz factor $\gamma_{ij} = -u_i \cdot u_j$ (Section~\ref{sec:moving}). Defining $\bar{g}_m \equiv g_m/\gamma_m$ therefore unifies static and moving constraints.
\begin{align}
  E_m &= g_m(\hat{E}_m) = \Delta_m + \alpha_m\hat{E}_m + \frac{1}{2}\beta_m\hat{E}_m^2 + \dots, \qquad \bar{g}_m \equiv \frac{g_m}{\gamma_m}, \nonumber \\
  \sum_{m=1}^N \bar{g}_m(\hat{E}_m) &- \sum_{1 \le a < b \le N} \tilde{\kappa}_{ab}\,\bar{g}_a(\hat{E}_a)\,\bar{g}_b(\hat{E}_b) = E_{\mathrm{tot}}.
  \label{eq:warp_constraint}
\end{align}
Define the redshift factor $F_m \equiv 1 - \sum_{n \ne m}\tilde{\kappa}_{mn}\bar{g}_n$. Designate one of the $N$ clocks as a fiducial watch, labeled $0$ (distinct from the background subscript in $\hat{E}_{m,0}$). Along the constraint surface, shifting dial energy $d\hat{E}_m$ shifts watch~$0$ by $d\hat{E}_0$, so Hamilton's equations equate $-\partial \hat{E}_0/\partial \hat{E}_m$ to the tick-rate ratio $dt_m/dt_0$ (with $\hat{\alpha}^{(0)}_0 \equiv 1$).
\begin{equation}
  \hat{\alpha}^{(0)}_m \equiv -\left.\frac{\partial \hat{E}_0}{\partial \hat{E}_m}\right|_{\mathrm{bg}} = \frac{F_m\,\bar{g}'_m}{F_0\,\bar{g}'_0}.
  \label{eq:rate_ratio}
\end{equation}
All single-clock slopes $\bar{g}'_m$ and Lorentz factors $\gamma_m$ disappear into $\hat{\alpha}^{(0)}_m$. Solving Eq.~\eqref{eq:warp_constraint} for reference watch~$r$, differentiating twice in $(\hat{E}_i, \hat{E}_j)$ ($i, j \ne r$), and normalizing by Eq.~\eqref{eq:rate_ratio} cancels every $\bar{g}'_m$ to all orders.
\begin{align}
  \hat{\Gamma}^{(r)}_{ij} &\equiv \frac{\hat{\alpha}^{(0)}_r}{\hat{\alpha}^{(0)}_i \hat{\alpha}^{(0)}_j}\,\frac{\partial^2 \hat{E}_r}{\partial \hat{E}_i\,\partial \hat{E}_j}
  = (F_0\,\bar{g}'_0)\Big[\mathcal{K}_{ij} - \mathcal{K}_{ir} - \mathcal{K}_{jr} - \Xi_r\Big] \qquad (i \ne j), \nonumber \\
  \mathcal{K}_{ab} &\equiv \frac{\tilde{\kappa}_{ab}}{F_a F_b},
  \qquad
  \Xi_r \equiv \frac{\bar{g}''_r}{F_r(\bar{g}'_r)^2}.
  \label{eq:warp_exact}
\end{align}
Here $\Xi_r$ is reference watch~$r$'s local nonlinear drift, which can mask pairwise coupling only in the degenerate $N = 3$ static case (Appendix~\ref{app:worldlines}).

Equation~\eqref{eq:warp_exact} obeys an exact \textbf{additive shift symmetry}: shifting $\mathcal{K}_{ab} \mapsto \mathcal{K}_{ab} + c_a + c_b$ with $\Xi_r \mapsto \Xi_r - 2c_r$ leaves every $\hat{\Gamma}^{(r)}_{ij}$ unchanged. Extracting geometry therefore follows two gauge protocols.

\begin{itemize}[itemsep=1.4pt, topsep=1.8pt]
  \item \textbf{Asymptotic linear watch (multiplicative gauge):} A distant linear watch $r = N$ ($\kappa_{iN} \to 0, \beta_N = 0$) sets $c_a = \Xi_N = 0$, leaving $\hat{\Gamma}^{(N)}_{ij} \propto \mathcal{K}_{ij} = \kappa_{ij}/(F_i F_j)$. Rest-mass shifts $\Delta_m$ still rescale couplings by $F_i F_j$, which M\"obius cross-ratios cancel to all orders.
  \begin{equation}
    \chi_{ijkl} = \frac{\mathcal{K}_{ij}\,\mathcal{K}_{kl}}{\mathcal{K}_{ik}\,\mathcal{K}_{jl}}
    = \frac{\kappa_{ij}\,\kappa_{kl}}{\kappa_{ik}\,\kappa_{jl}}
    = \frac{r_{ik}\,r_{jl}}{r_{ij}\,r_{kl}}.
    \label{eq:redshift_gauge}
  \end{equation}
  \item \textbf{Nearby warped watch (additive gauge):} For $\Xi_r \ne 0$ and $\kappa_{ir} \ne 0$, the four-clock difference among distinct observed clocks $i, j, k, l \ne r$ cancels both $\Xi_r$ and $\mathcal{K}_{ir}$.
  \begin{equation}
    \Delta_{ijkl} \equiv \hat{\Gamma}^{(r)}_{ij} + \hat{\Gamma}^{(r)}_{kl} - \hat{\Gamma}^{(r)}_{ik} - \hat{\Gamma}^{(r)}_{jl}
    = (F_0\,\bar{g}'_0)\bigl(\mathcal{K}_{ij} + \mathcal{K}_{kl} - \mathcal{K}_{ik} - \mathcal{K}_{jl}\bigr).
    \label{eq:delta_ijkl}
  \end{equation}
  Dividing out $F_0\bar{g}'_0$ leaves $\frac{N_{\mathrm{obs}}(N_{\mathrm{obs}}-3)}{2} - 1$ projective ratios $\Delta/\|\Delta\|$ invariant to $5.3\times 10^{-15}$ for $N_{\mathrm{obs}} = N - 1$ observed clocks. For test clocks ($F_a \to 1$), counting against 3D positions modulo rigid motions and global scale requires $\frac{N_{\mathrm{obs}}(N_{\mathrm{obs}}-3)}{2} - 1 \ge 3N_{\mathrm{obs}} - 7$, recovering 3D Euclidean positions to $5\times 10^{-15}$ once $N_{\mathrm{obs}} \ge 8$.
\end{itemize}

\subsection{Conformal Blindness vs.\ Fixed-Horizon 4D Mass}
\label{sec:yamabe}

Because cross-ratios strip away every local multiplicative redshift factor, static warped clocks naturally probe conformal three-geometry rather than raw metric distances. Equation~\eqref{eq:redshift_gauge} is the Weyl transformation law of the \textbf{3D Yamabe conformal Laplacian} $\mathcal{L}_\gamma = -\Delta_\gamma + \frac{1}{8}R_\gamma$, which governs static potentials in York's initial-value formulation of General Relativity~\cite{York:1971,York:1972}. Under a local spatial rescaling $\gamma_{ab} \to \Omega^4\gamma_{ab}$, its Green's function rescales purely at endpoints.
\begin{equation}
  G^{\mathrm{Yam}}_{\Omega^4\gamma}(\mathbf{x}_i,\mathbf{x}_j) = \Omega(\mathbf{x}_i)^{-1}\Omega(\mathbf{x}_j)^{-1}\,G^{\mathrm{Yam}}_\gamma(\mathbf{x}_i,\mathbf{x}_j).
  \label{eq:yamabe_weyl}
\end{equation}
We quantify departures from flat space by the RMS shift of all log-cross-ratios $\ln\chi_{ijkl}$. Under Yamabe coupling, every conformally flat slice, including $\mathbb{R}^3$, $S^3$, Schwarzschild, and $K$-black-hole Brill-Lindquist data~\cite{BrillLindquist:1963}, vanishes to machine precision (Table~\ref{tab:conformal}). Only the \textbf{3D Cotton-York tensor}, which measures departures from 3D conformal flatness, breaks $\chi_{ijkl}$. Born-approximation quadrupole tidal shear scales linearly in amplitude $\epsilon$, and numerical 2D axisymmetric GR solutions on constant-$t$ Kerr slices grow quadratically in spin $a^2$ (Fig.~\ref{fig:conf_sig}a). Secondary checks on $S^3$ and flat oblate coordinates appear in Appendix~\ref{app:worldlines}.

\begin{table}[t]
\centering
\scriptsize
\setlength{\tabcolsep}{3.0pt}
\begin{tabular}{@{}lccc@{}}
\toprule
Static Coupling Operator & Background Geometry & Scaling & Flat-$\mathbb{R}^3$ M\"obius RMS \\
\midrule
3D Yamabe ($\mathcal{L}_\gamma = -\Delta_\gamma + \frac{1}{8}R_\gamma$) & Flat, $S^3$, Schw., $K$-BH BL & Blind & $(1.5\text{ to }5.6)\times 10^{-16}$ \\
3D Yamabe ($\mathcal{L}_\gamma$, Born) & Quadrupole shear ($\epsilon = 0.01, 0.50$) & $\epsilon^{1.000}$ & $7.78\times 10^{-6},\; 3.89\times 10^{-4}$ \\
3D Yamabe ($\mathcal{L}_\gamma$, 2D GR PDE) & Kerr ($M=1$; $a = 0.1, 0.4, 0.9$) & $a^{2.0}$ & $1.94\times 10^{-5},\; 3.36\times 10^{-4},\; 2.81\times 10^{-3}$ \\
\midrule
4D Static Scalar ($\Box_4\phi = -4\pi\rho$) & Schwarzschild ($M = 0.01, 0.50$) & $M^{2.000}$ & $4.21\times 10^{-7},\; 1.05\times 10^{-3}$ \\
Copson-Linet electrostatics ($Q_{\mathrm{BH}} = 0$)~\cite{Copson:1928,Linet:1976} & Schwarzschild ($M = 0.01, 0.50$) & $M^{1.000}$ & $6.89\times 10^{-4},\; 3.29\times 10^{-2}$ \\
\textbf{Exact 4D GR ADM (fixed $M_{\mathrm{BH}}$)} & \textbf{Schw. ($M = 0.01, 0.50, 1.0$)} & $\mathbf{M^{1.001}}$ & $\mathbf{6.92\times 10^{-4},\; 4.22\times 10^{-2},\; 1.19\times 10^{-1}}$ \\
\bottomrule
\end{tabular}
\caption{Static warped clocks ($N_{\mathrm{obs}} = 8$ observed clocks, $140$ log-cross-ratios): 3D Yamabe blindness (including $K$-BH Brill-Lindquist, BL) versus Cotton-York curvature and fixed-horizon 4D GR ADM (1PN Einstein-Infeld-Hoffmann) linear mass detection.}
\label{tab:conformal}
\end{table}

However, $G^{\mathrm{Yam}}$ is \emph{not} full 4D static GR. In time-symmetric Brill-Lindquist initial data~\cite{BrillLindquist:1963}, each black hole connects through a wormhole throat to a second asymptotic sheet. Leaving its bare puncture parameter unconstrained lets test-clock field lines leak across that throat. Holding the central black hole's Brill-Lindquist \textbf{throat (horizon) mass} $M_{\mathrm{BH}}$ fixed (matching irreducible horizon mass through 1PN; Appendix~\ref{app:worldlines}) yields the all-orders Arnowitt-Deser-Misner (ADM) coupling $\kappa^{\mathrm{ADM}}_{ij}$.
\begin{align}
  \kappa^{\mathrm{ADM}}_{ij} &\equiv -\left.\frac{\partial^2 E_{\mathrm{ADM}}}{\partial m_i\,\partial m_j}\right|_{M_{\mathrm{BH}}}
  = \frac{G(N_i + N_j)}{2\,\psi_i\psi_j\,|x_i - x_j|} - \frac{G^2 M(2 + N_i + N_j)}{4\,\psi_i\psi_j\,r_i r_j}, \nonumber \\
  \tilde{\kappa}^{\mathrm{ADM}}_{ij} &\equiv \frac{\kappa^{\mathrm{ADM}}_{ij}}{N_i N_j}
  = \frac{G}{|x_i - x_j|} - \frac{G^2 M}{r_i r_j} + \Ord(G^3 M^2).
  \label{eq:eih_normal}
\end{align}
Here $M \equiv M_{\mathrm{BH}}$, while $\psi_i = 1 + GM/(2r_i)$ and $N_i = [1 - GM/(2r_i)]/\psi_i$ are the isotropic Schwarzschild conformal factor and lapse. Absorbing $N_i N_j$ into local clock rates gives $\tilde{\kappa}^{\mathrm{ADM}}_{ij}$, matching the 1PN Einstein-Infeld-Hoffmann (EIH) static three-body interaction~\cite{EIH:1938}.

The mechanism is a non-local horizon constraint rather than local tidal curvature. Fixing $M_{\mathrm{BH}}$ forces zero net gravitational flux across the horizon and injects the rank-1 monopole image $-G^2 M/(r_i r_j)$, which local warps $F_i F_j$ cannot absorb. Static warped clocks in 4D GR therefore detect Schwarzschild mass $M$ linearly at $\Ord(GM/R)$ (Table~\ref{tab:conformal}, Fig.~\ref{fig:conf_sig}a). The same boundary mechanism underlies Copson-Linet electrostatic image charges~\cite{Copson:1928,Linet:1976} and fixed-horizon binaries (Appendix~\ref{app:worldlines}).

Yet static warped clocks sense local electric Weyl curvature $E_{ab} = C_{0a0b}$ only at $\Ord(M^2)$. A 4D static scalar ($\Box_4\phi = -4\pi\rho$), which lacks the horizon monopole image, confirms this quadratic response in Table~\ref{tab:conformal}. Uncovering Lorentzian signature and local 4D curvature at linear order requires letting the clocks move.

\section{Moving Warped Clocks and Local 4D Geometry}
\label{sec:moving}

Put $N$ clocks on relativistic worldlines with 4-velocities $u_i^\mu$, relative speed $v_{\mathrm{rel}}$, and relative Lorentz factors $\gamma_{ij} = -u_i \cdot u_j$. Picture two passing spacecraft carrying ticking clocks. Because gravity is spin-2, contracting the linearized graviton propagator with boosted stress tensors multiplies their pull by a velocity factor. That factor flips sign between Lorentzian rapidity and the 4D Euclidean angle $\theta_{ij}$ between worldline tangents.
\begin{equation}
  2(u_i \cdot u_j)^2 - 1 =
  \begin{cases}
    2\gamma_{ij}^2 - 1 \approx 1 + 2v_{\mathrm{rel}}^2 > 1 & \text{Lorentzian }(-,+,+,+)\text{ (enhances gravity)},\\[2pt]
    2\cos^2\theta_{ij} - 1 \approx 1 - 2v_{\mathrm{rel}}^2 \le 1 & \text{Euclidean }(+,+,+,+)\text{ (suppresses gravity)}.
  \end{cases}
  \label{eq:spin2_flip}
\end{equation}
We use the instantaneous, zero-energy-transfer ($q^0 = 0$) 1PM spin-2 model, omitting 1PN retardation and velocity-dependent (Darwin) corrections. Replacing $H_i \mapsto H_i/\gamma_i$ and $\kappa_{ij} \mapsto \tilde{\kappa}_{ij}$, with $\tilde{\kappa}_{ij} = G(2\gamma_{ij}^2 - 1)/r_{ij}(t)$, generalizes Eq.~\eqref{eq:constraint} to fixed worldlines and matches Eq.~\eqref{eq:warp_constraint}.

\subsection{Lorentzian Signature from Spin-2 Gravity}
\label{sec:signature}

To test whether this spin-2 velocity flip survives complete clock sabotage, we apply arbitrary smooth cubic dial warps $E_m = g_m(\hat{E}_m)$ to every moving clock. Section~\ref{sec:warp_lemma} applies with $\gamma_m > 1$: every $\gamma_i$ and slope $\bar{g}'_i$ cancels in Eq.~\eqref{eq:warp_exact}, leaving $\Delta/\|\Delta\|$ invariant to $5.3\times 10^{-15}$ and isolating background geometry in the test-clock limit $F_a \to 1$.

\begin{figure}[t]
  \centering
  \includegraphics[width=0.95\textwidth]{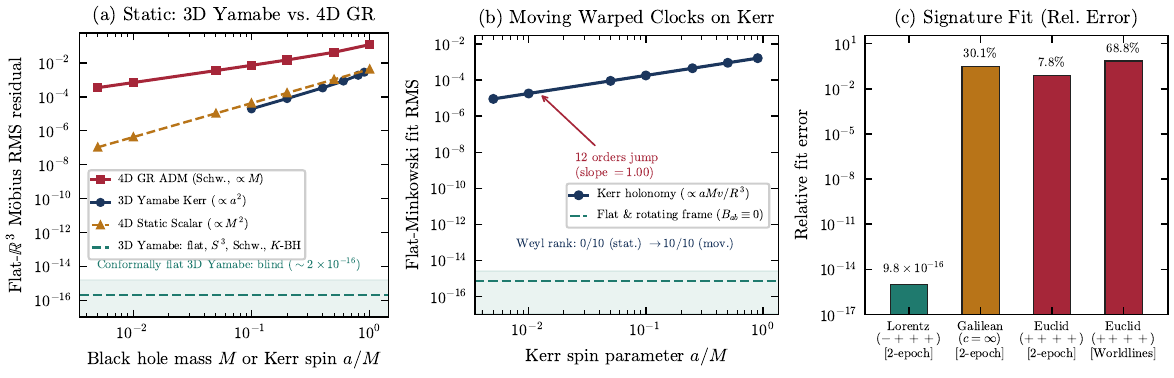}
  \caption{(a) Static warped clocks ($N_{\mathrm{obs}}=8$): 3D Yamabe blindness ($\sim 2\times 10^{-16}$) vs.\ Kerr Cotton-York ($\propto a^2$), 4D scalar ($\propto M^2$), and fixed-horizon 4D GR ADM ($\propto M$). (b) Moving cubic-warped clocks ($N=16$, $N_{\mathrm{obs}}=15$) on Kerr: flat/rotating frames sit at $\sim 7\times 10^{-16}$, while parallel-transport holonomy detects spin at $\Ord(aMv/R^3)$ ($12$ orders above null) and lifts Weyl rank from $0/10$ to $10/10$. (c) Signature fits: blind two-epoch Lorentzian hits $9.8\times 10^{-16}$, while Galilean misses by $30.1\%$
  and Euclidean by $7.8\%$
  (two-epoch) and $68.8\%$
  (worldlines).}
  \label{fig:conf_sig}
\end{figure}

A single unretarded instant cannot separate velocities from positions. We therefore test three distance modes sharing the same spin-2 factor $2\gamma_{ij}^2 - 1$: closest-approach impact parameters $b_{ij}$ with no time slice, single-instant retarded Li\'enard-Wiechert distances, and two-epoch separations $r_{ij}(t)$ at $t = 0, \Delta t$. The Jacobian rank of $\Delta/\|\Delta\|$ fixes the minimum observed-clock count $N_{\mathrm{obs},\min}$ matching the invariant worldline degrees of freedom modulo global symmetries (Table~\ref{tab:minN}).

Parameterize the 4D proper-time element by $d\tau^2 = dt^2 - \kappa_{\mathrm{sig}}\,d\mathbf{x}^2$ with $\kappa_{\mathrm{sig}} = 1/c^2$, so Lorentzian, Galilean ($c \to \infty$), and 4D Euclidean spacetimes sit at $\kappa_{\mathrm{sig}} = +1, 0, -1$. On $N_{\mathrm{obs}} = 10$ two-epoch warped clocks, a blind continuous search locks onto $\kappa_{\mathrm{sig}} = +1.000000$ to $9.8\times 10^{-16}$, whereas Galilean misses by $30.1\%$
and Euclidean by $7.8\%$
(Fig.~\ref{fig:conf_sig}c). On $N_{\mathrm{obs}} = 15$ pure relativistic worldlines, Lorentzian fits recover all 105 factors $\gamma_{ij}$ to $1.6\times 10^{-13}$, while 4D Euclidean fails globally with $68.8\%$
error. Full mode diagnostics and ablations appear in Appendix~\ref{app:worldlines}.

\begin{table}[t]
\centering
\footnotesize
\setlength{\tabcolsep}{3.2pt}
\begin{tabular}{@{}lccc@{}}
\toprule
3+1D Moving-Clock Observation Mode & Invariant degrees of freedom & $N_{\mathrm{obs},\min}$ (unwarped) & $N_{\mathrm{obs},\min}$ (warped) \\
\midrule
Pure covariant worldlines ($(2\gamma_{ij}^2-1)/b_{ij}$, no time slice) & $6N_{\mathrm{obs}} - 10$ & $12$ & $14$ \\
Single-instant retarded light-cone positions & $6N_{\mathrm{obs}} - 6$ & $12$ & $15$ \\
Two-epoch snapshots ($t = 0, \Delta t$; fixes signature \& $v/c$) & $6N_{\mathrm{obs}} - 6$ & $6$ & $9$ \\
\bottomrule
\end{tabular}
\caption{Minimum observed-clock counts $N_{\mathrm{obs}}$ (excluding the reference watch) for 3+1D worldline reconstruction from exact Jacobian-rank sweeps ($b_{ij}$ is closest-approach impact parameter; retarded mode uses Li\'enard-Wiechert distance). Listed degrees of freedom apply to unwarped couplings; warped projective ratios $\Delta/\|\Delta\|$ additionally mod out global scale $s_0$ (one fewer degree of freedom for pure-worldline and retarded modes, without changing $N_{\mathrm{obs},\min}$).}
\label{tab:minN}
\end{table}

\subsection{Kerr Frame-Dragging and Full 4D Weyl Rank}
\label{sec:weyl}

Flat-space trajectories establish metric signature, so we next place moving warped clocks in curved four-dimensional spacetimes ($F_a \to 1$) to determine how much of the Riemann tensor survives. Nonlinear dial warps erase every one-body shift, including the one-body Kerr gravitomagnetic clock effect $d\tau_i/dt = \gamma_i^{-1}(1 - \gamma_i^2\mathbf{A}_i\cdot\mathbf{v}_i)$, where $\mathbf{A}_i$ is the gravitomagnetic vector potential of mass currents. Yet comparing 4-velocities of separated clocks requires parallel-transporting $u_j^{\rho'}$ along the connecting geodesic via the parallel propagator $g^\nu{}_{\rho'}(x_i,x_j)$.

We use the direct light-cone part of the curved-space graviton propagator (its leading Hadamard piece), $\mathcal{K}_{ij} = G[2(\gamma_{ij}^{\mathrm{PT}})^2 - 1]/r_{\mathrm{harm}}$, with harmonic-coordinate separation $r_{\mathrm{harm}}$, omitting the curvature-scattered Lichnerowicz tail inside the light cone at $\Ord(Ev^2)$. Appendix~\ref{app:worldlines} verifies that this denominator stays flat through $\Ord(E)$.

In Riemann normal coordinates $x_i^\rho$, the transported inner product $\gamma_{ij}^{\mathrm{PT}}$ retains a curvature holonomy $\delta\gamma_{ij}^{\mathrm{PT,RNC}}$ whose $\Ord(v)$ magnetic-Weyl expansion is Eq.~\eqref{eq:app_weyl_B}. In a stationary (Killing) observer orthonormal frame ($e_{(0)} = \partial_t$, $g_{0a} = +A_a$) with gravitomagnetic field $\mathbf{B}_{\mathrm{gm}} = \nabla\times\mathbf{A}$, the $\Ord(v)$ holonomy takes a line-integral form.
\begin{align}
  \gamma_{ij}^{\mathrm{PT}} &= -g_{\mu\nu}(x_i)\,u_i^\mu\,g^\nu{}_{\rho'}(x_i,x_j)\,u_j^{\rho'},
  \qquad
  \delta\gamma_{ij}^{\mathrm{PT,RNC}} = -\frac{1}{2}\,R_{\mu\nu\rho\sigma}\,u_i^\mu u_j^\nu x_i^\rho x_j^\sigma, \nonumber \\
  \delta\gamma_{ij}^{\mathrm{PT,stat}}\Big|_{\Ord(v)} &= \frac{1}{2}\gamma_i\gamma_j\big((\mathbf{x}_i - \mathbf{x}_j)\times(\mathbf{v}_i - \mathbf{v}_j)\big)\cdot\int_0^1 ds\,\mathbf{B}_{\mathrm{gm}}\big(\mathbf{x}_j + s(\mathbf{x}_i - \mathbf{x}_j)\big).
  \label{eq:pt_holonomy}
\end{align}
Fourth-order Runge-Kutta (RK4) parallel-transport integration matches Eq.~\eqref{eq:pt_holonomy} to $6.4\times 10^{-7}$. Any constant field $\mathbf{B}_{\mathrm{gm}} = 2\boldsymbol{\Omega}$ in $\delta\gamma_{ij}^{\mathrm{PT,stat}}$ corresponds to a rigid-frame velocity shift that drops out under flat-space projection. Magnetic Weyl curvature $B_{ab} \equiv \frac{1}{2}\epsilon_{acd} R^{cd}{}_{0b}$ then enters linearly at $\Ord(v)$ (Appendix~\ref{app:worldlines}), while electric Weyl curvature $E_{ab} = C_{0a0b}$ enters linearly at $\Ord(v^2)$.

We test $N = 16$ cubic-warped moving clocks, comprising one reference watch and $N_{\mathrm{obs}} = 15$ observed clocks to resolve all ten linear Weyl components (Fig.~\ref{fig:conf_sig}b). Null frames, including flat Minkowski space, an exact uniformly rotating frame, and constant coordinate shear, all vanish to machine zero ($\le 2.90\times 10^{-15}$). Kerr angular momentum jumps $12$ orders above null, with $\mathrm{RMS}/a = 1.82\times 10^{-3}$. Because normalizing by $\mathcal{K}_{ij} \propto 1/R$ divides out one power of $1/R$, this projective shift scales linearly in spin $a$, velocity $v$, and $1/R^2$, matching $\delta\mathcal{K}_{ij} \propto aMv/R^3$.

Projecting the Jacobian of $\Delta/\|\Delta\|$ with respect to the ten linear Weyl components orthogonal to the flat-space tangent space removes any signal mimicked by shifting clock trajectories in Minkowski space. That projection lifts linear Weyl rank from \textbf{0/10} (static) to \textbf{10/10} (moving) via $\delta\gamma_{ij}^{\mathrm{PT}}$, resolving all five $B_{ab}$ components at $\Ord(v)$ and all five $E_{ab}$ components at $\Ord(v^2)$. Secondary moving-clock checks confirm linear sensitivity to vacuum plane gravitational waves and quadratic sensitivity to de~Sitter Ricci curvature (Appendix~\ref{app:worldlines}).

Having seen what localized gravitating clocks forbid and what geometry they reveal, we now ask where this clock-mechanics picture meets continuum quantum fields.

\section{Continuum QFT Cavities and Crossed-Product Transduction}
\label{sec:fields}

\begin{figure}[t]
  \centering
  \includegraphics[width=0.81\textwidth]{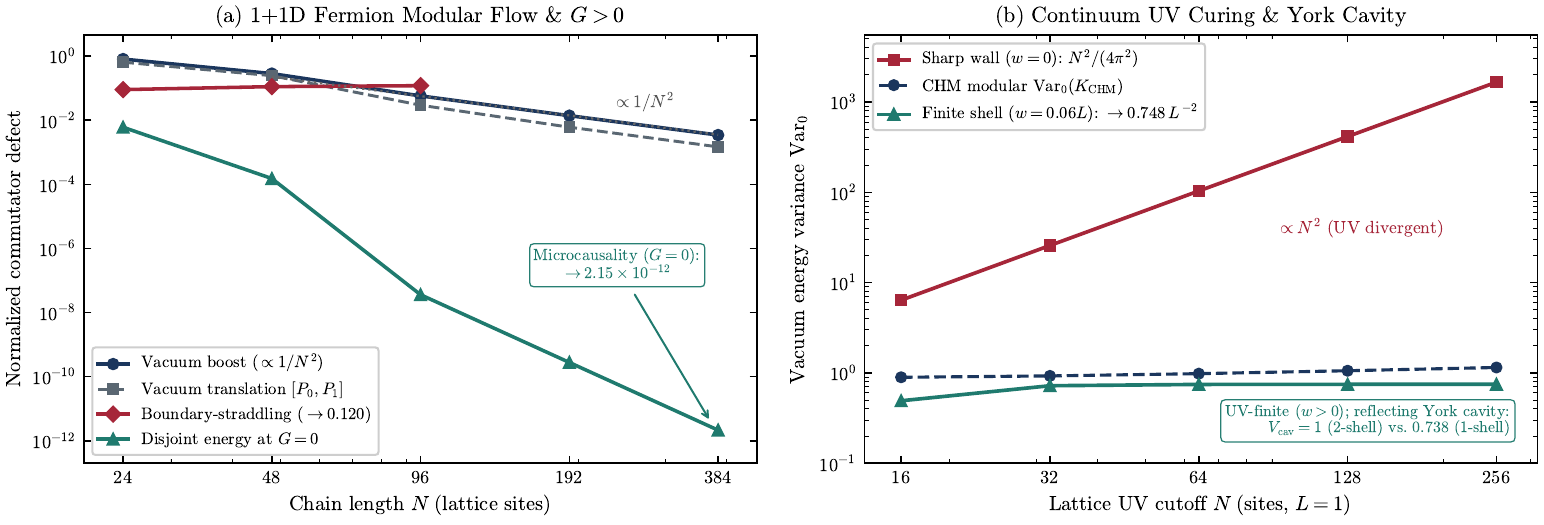}
  \caption{(a) 1+1D massless Dirac chain ($L = 1$, lattice sites $N_{\mathrm{sites}}$ labeled $N$ on axes): chiral nested boosts converge as $1/N_{\mathrm{sites}}^2$, boundary-straddling energy shifts $i[K_2^{\mathrm{full}}, K_1^{\mathrm{full}}]$ by $0.120$, and spacelike energy vanishes at $G = 0$ ($2.15\times 10^{-12}$). (b) UV audit ($N_{\mathrm{sites}} = 16$ to $256$): a sharp wall ($w = 0$) diverges as $N_{\mathrm{sites}}^2/(4\pi^2 L^2)$, finite width ($w = 0.06L$) saturates at $0.748\,L^{-2}$, and a reflecting York cavity keeps $V_{\mathrm{cav}} = 1$ for two shells (versus $0.738$ for one).}
  \label{fig:qft_mod}
\end{figure}

In continuum quantum field theory (QFT), empty vacuum inside a spatial region~$R$ is entangled across its boundary with the exterior. Its reduced state $\rho_R$ defines an intrinsic modular Hamiltonian $K_R = -\ln\rho_R$ generating a local modular flow $\sigma_t$ on the region's observable algebra $\mathcal{M}$~\cite{Borchers:1992,Wiesbrock:1993}. Gravitationally dressing $\mathcal{M}$ to an observer's clock with canonical time $\hat{T}$ and conjugate energy $\hat{X}$ ($[\hat{T}, \hat{X}] = i$) restricts to time-translation-invariant observables. This forms the von Neumann crossed product $\widehat{\mathcal{M}} = \mathcal{M}\rtimes_{\sigma_t}\mathbb{R}$, the continuum counterpart of $\hat{C} = 0$~\cite{Witten:2022,CLPW:2023,CPW:2023,Witten:2024,DeVuyst:2025}. We test both halves of our localized-clock story here: first how two-shell shielding meets continuum cavity boundaries, and second how clock warping acts on crossed products.

\subsection{Modular Flow, Ultraviolet Curing, and \texorpdfstring{Type~$\mathrm{II}_1$}{Type II1} Boundaries}
\label{sec:qft_modular}

To test Section~\ref{sec:vise}'s cavity shielding in a continuum field theory, we place a massless Dirac fermion inside a 1+1D cavity of length $L = 1$. We solve its lattice ground state via Peschel's free-fermion correlation-matrix method~\cite{Peschel:2003}, writing $N_{\mathrm{sites}}$ for the site count. Horizontal axes in Fig.~\ref{fig:qft_mod} label this count as $N$, and full chain sizes appear in Appendix~\ref{app:fermion}.

We first ask whether continuum modular flow can couple to distant clocks at all when $G = 0$. For two nested intervals $R_2 \subset R_1$ sharing one endpoint, the full vacuum modular Hamiltonians $K_i^{\mathrm{full}} = K_{R_i} - K_{\bar{R}_i}$ in a single chiral sector (acting on right-moving packets in the interior) obey the 1+1D boost identity $i[K_2^{\mathrm{full}}, K_1^{\mathrm{full}}] = 2\pi(K_1^{\mathrm{full}} - K_2^{\mathrm{full}})$. Its lattice error converges as $1/N_{\mathrm{sites}}^2$, reaching $3.45\times 10^{-3}$ at $N_{\mathrm{sites}} = 384$.

An energy packet straddling the shared boundary shifts $i[K_2^{\mathrm{full}}, K_1^{\mathrm{full}}]$ by relative spectral norm $0.120$, whereas microcausality suppresses a spacelike-separated packet to $2.15\times 10^{-12}$ at $G = 0$. Gravitational dressing ($G > 0$) is therefore required to couple distant energy into $K_R$ (Fig.~\ref{fig:qft_mod}a).

Turning on a cavity shell coupled to the regional field Hamiltonian $\hat{H}_R$ confronts boundary ultraviolet (UV) fluctuations. An abrupt wall ($w = 0$) hits infinite boundary entanglement, driving the vacuum energy variance $\Var_0(\hat{H}_R)$ quadratically divergent as $N_{\mathrm{sites}}^2/(4\pi^2 L^2)$. Giving the shell finite thickness $w = 0.06L$ softens the cutoff and saturates $\Var_0(\hat{H}_R)$ at $0.748\,L^{-2}$. Inside a reflecting York cavity box~\cite{York:1986}, two entangled shells hold a cavity field-mode probe at $V_{\mathrm{cav}} = 1$ for all $N_{\mathrm{sites}}$, whereas a single shell drops to $V_{\mathrm{cav}} = 0.738$ (Fig.~\ref{fig:qft_mod}b).

Because Section~\ref{sec:shells}'s two-shell dark manifold has finite energy bandwidth $(R_2 - R_1)/(2G)$, a natural follow-up is whether it yields a flat-space finite-entropy Type~$\mathrm{II}_1$ algebra~\cite{Witten:2022,CLPW:2023,CPW:2023,Witten:2024,JSS:2023,KLS:2025}. Three obstructions rule this out. Under uniform interior time translation, $99.6\%$
of a localized interior wavepacket's norm leaks out of an open causal diamond. The exact Casini-Huerta-Myers diamond generator $K_{\mathrm{CHM}}$~\cite{CHM:2011} carries a local weight that tapers parabolically to zero at the diamond edge. Replacing it with a uniform inverse-temperature generator $\beta H_{\mathrm{in}}$ misses the modular free-energy identity by $45\%$
at $r = 0.80 R_1$.

Adding a reflecting wall stops leakage but collapses the interior algebra to discrete-mode Type~$\mathrm{I}_\infty$ quantum mechanics. Around a black hole, the dark-manifold bandwidth diverges as $1/G$ in the perturbative $G \to 0$ limit unless $M_{\mathrm{ADM}}$ is bounded above, in which case one shell already gives Type~$\mathrm{II}_1$.

\subsection{Gravitational Transduction Beyond Takesaki Duality}
\label{sec:takesaki}

We next test how the clock-warping transformations of Sections~\ref{sec:conformal} and~\ref{sec:moving} act on the gravitational crossed-product algebra $\widehat{\mathcal{M}} = \mathcal{M}\rtimes_{\sigma_t}\mathbb{R}$~\cite{Witten:2022,DeVuyst:2025}, writing $\operatorname{Ad}(U)(A) \equiv U A U^\dagger$ for unitary conjugation. Takesaki's dual scaling automorphism $\theta_s = \operatorname{Ad}(e^{-is\hat{T}})$~\cite{Takesaki:1973} is the internal algebra symmetry that adds a constant shift $s$ to the observer's clock energy ($\hat{X} \mapsto \hat{X} + s$). Clock warping differs from $\theta_s$ the way stretching a ruler differs from sliding it.

While $\theta_s$ slides clock energy \emph{additively} and maps $\widehat{\mathcal{M}}$ onto itself, a linear rate dilation $U_F = e^{-i\ln(F)\hat{D}}$ generated by $\hat{D} \equiv (\hat{T}\hat{X} + \hat{X}\hat{T})/2$ stretches the clock \emph{multiplicatively} ($\hat{X} \mapsto F\hat{X}$, $\hat{T} \mapsto F^{-1}\hat{T}$). Because $\hat{T}$ and $\hat{D}$ close into the non-abelian affine group $\mathrm{Aff}(1,\mathbb{R})$, $U_F$ leaves $\widehat{\mathcal{M}}$ and maps it onto a \textbf{distinct, unitarily isomorphic von Neumann algebra} $\mathcal{M}\rtimes_{\sigma_{t/F}}\mathbb{R} \neq \widehat{\mathcal{M}}$ with rescaled modular flow.

Clock warping is thus not intra-algebra Takesaki duality. Turning on gravity ($G > 0$) in Eq.~\eqref{eq:constraint} \textbf{transduces} an additive Takesaki rest-mass shift $\Delta_m$ on observer~$m$ into a multiplicative Tolman rate dilation $F_i$ on every other observer $i \ne m$. Under $\sigma_{t/F_i}$, the Kubo-Martin-Schwinger (KMS) modular period in clock-$i$ time rescales as $\beta_i^{\mathrm{th}} \mapsto F_i\,\beta_i^{\mathrm{th}}$, matching Tolman's redshifted local temperature $T_i^{\mathrm{th}} = T_\infty^{\mathrm{th}} / F_i$.
\begin{equation}
  [\hat{T}, \hat{D}] = i\hat{T},
  \qquad
  F_i = 1 - \sum_{m \ne i} \kappa_{im}\Delta_m.
  \label{eq:transduction}
\end{equation}
For invertible $\kappa_{ij}$, signed shifts $\Delta_m \in \mathbb{R}$ on unbounded-energy Type~$\mathrm{II}_\infty$ observer clocks make the dilation vector $(F_1, \dots, F_N)$ locally span $(\mathbb{R}_{>0})^N$. Restricting to positive shifts $\Delta_m \ge 0$ covers a redshift sub-cone inside $(0, 1]^N$.

\section{Conclusion and Open Problems}
\label{sec:open}

Our results rest on four approximations: weak-field covariant POVMs, spherical thin-shell GR, instantaneous 1PM spin-2 couplings, and leading-Hadamard parallel transport. Within that scope, one timeless gravitational constraint links timing limits and spacetime geometry into a single chain. Pairwise back-reaction enforces a fixed-radius timing floor that concentric shells can export locally down to a causal ZPF plateau, while compactness and horizon collapse still preserve Salecker-Wigner. Inverting that indestructible coupling turns arbitrary clock miscalibration into a probe of 4D horizon mass, Lorentzian signature, full linearized Weyl curvature, and Takesaki-to-Tolman transduction across continuum quantum fields. Three open problems follow.

\begin{enumerate}[itemsep=1.2pt, topsep=2.0pt]
  \item \textbf{Non-spherical shells and radiation:} Extend quantized shielding (Section~\ref{sec:shells}) to $\ell \ge 2$ tidal modes and on-shell gravitational radiation in 3+1D GR.
  \item \textbf{Interacting $G > 0$ field clocks:} Unite localized clocks (Sections~\ref{sec:vise}--\ref{sec:moving}) with continuum modular flow (Section~\ref{sec:fields}) in interacting QFT, including finite-horizon thermal graviton scattering.
  \item \textbf{Strong-field tomography ($F_a \ne 1$):} Extend Section~\ref{sec:moving} beyond $F_a \to 1$ to separate curvature when strong self-gravity factors $F_a F_b$ and nearby-reference shifts $(\mathcal{K}_{ir}, \Xi_r)$ are simultaneously present.
\end{enumerate}

\paragraph{Code Availability and AI-Assistance Statement.}
All checks, simulations, inversions, and figures are reproduced by four self-contained scripts in \texttt{anc/}: \texttt{verify\_\allowbreak clock\_\allowbreak limits\_\allowbreak and\_\allowbreak shells.py}, \texttt{verify\_\allowbreak warped\_\allowbreak spacetime\_\allowbreak geometry.py}, \texttt{verify\_\allowbreak qft\_\allowbreak cavities\_\allowbreak and\_\allowbreak transduction.py}, and \texttt{make\_\allowbreak figures.py}; each exits zero under \mbox{\texttt{python3 -W error}}. The author's core background is in theoretical high-energy physics. Large language model assistants (Google Gemini / Antigravity) helped bridge adjacent formalisms, isolate core ingredients, assist derivations and Python scripts, and edit \LaTeX{}. All statements, proofs, and scripts were reviewed by the author and can be checked from the text and code.

\FloatBarrier
\appendix
\titleformat{\section}{\large\bfseries}{Appendix~\thesection:}{0.55em}{}
\addtocontents{toc}{\protect\renewcommand{\protect\cftsecpresnum}{Appendix~}\protect\renewcommand{\protect\cftsecaftersnum}{:}\protect\setlength{\protect\cftsecnumwidth}{6.6em}}

\section{Technical Checks and Parameter Conventions}
\label{app:technical}

\subsection{Non-Gaussian States, Central-BH, and Elastic Shell Edge Cases}
\label{app:shells}

In Section~\ref{sec:nogo}, at larger gravitational phase $\varphi_G \equiv G\Delta E_S^2 T/r$, non-Gaussian fixed-radius states exceed the Gaussian ceiling~\eqref{eq:Vmax_nogo} at one chosen frequency $\Delta E_S$ while still obeying Eq.~\eqref{eq:rms_nogo}. A heavy-tailed Laplace energy distribution has Fourier characteristic function $|\phi(\alpha)| = (1 + \alpha^2\sigma^2/2)^{-1}$, decaying algebraically rather than exponentially at large phase $\alpha = \kappa\Delta E_S T$. A Harper state (the minimum phase-uncertainty eigenstate of a periodic discrete clock Hamiltonian) reaches visibility $0.4558$ versus the Gaussian ceiling $0.3679$ at $\varphi_G = 2$. At $\varphi_G = 2\pi$, a smooth $L^2(\mathbb{R})$ GKP comb of equally spaced narrow energy peaks aligns gravitational phases modulo $2\pi$ and reaches visibility $0.981$. Timing a Hawking probe ($\Delta E_S \sim T_H$) at $r \sim 2GM$ over the Page time $T_{\mathrm{Page}} = 2560\pi G^2 M^3$ leaves $V_{\max} \sim e^{-10/\pi} \approx 0.0415$, up to order-unity greybody, species, and near-horizon factors.

In Section~\ref{sec:shells}, Table~\ref{tab:dark_clock} evaluates the four-body static constraint for probe~$S$, clock shells $(1, 2)$, and reference watch~$N$ at $\kappa_{S1}=0.06$, $\kappa_{S2}=0.025$, $\kappa_{12}=0.015$, $\kappa_{SN}=\kappa_{1N}=\kappa_{2N}=0.005$, and $\kappa_{\mathrm{ext}}=0.02$. In exact Israel thin-shell GR, imposing the static Dominant Energy Condition ($|p_a| \le \Sigma_a$, where $\Sigma_a$ is surface energy density and $p_a$ is tangential pressure) retains $24/25$ (a $4.0\%$
trim, rising to a $20\%$
trim as $R_2 \to R_1$) of the geometric bandwidth $(R_2 - R_1)/(2G)$ at $N_{\mathrm{in}} = 1/5$ for $R_2 \ge 2R_1$. Causal linearized radial stability ($c_s^2 = dp/d\Sigma \le 1$) rules out the static DEC summit $N_{\mathrm{in}} = 1/5$ (requiring superluminal $c_s^2 \ge 4.75$) and enforces
\begin{equation}
  c_{s,\min}^2(N_{\mathrm{in}}) = \frac{(1 - N_{\mathrm{in}})(1 + 2N_{\mathrm{in}} + 3N_{\mathrm{in}}^2)}{4N_{\mathrm{in}}^2(1 + 3N_{\mathrm{in}})} \le 1
  \quad\Longleftrightarrow\quad
  15N_{\mathrm{in}}^3 + 3N_{\mathrm{in}}^2 - N_{\mathrm{in}} - 1 \ge 0,
  \label{eq:app_causal_poly}
\end{equation}
restricting flat-space cavities to $N_{\mathrm{in}} \ge 0.3953$ ($84.4\%$
of geometric bandwidth).

When a central black hole of mass $M_{\mathrm{BH}}$ sits inside the cavity, define the interior time-dilation factor $\alpha_0 = N_{\mathrm{in}}$ and inner-shell lapse ratio $x \equiv \sqrt{(1 - 2GM_1/R_1)/(1 - 2GM_{\mathrm{BH}}/R_1)} \in [\alpha_0, 1]$. At fixed $(\alpha_0, x)$, exact Israel matching splits the ADM mass into $M_{\mathrm{ADM}} = \alpha_0^2 M_{\mathrm{BH}} + E_{\mathrm{dark}}(x)$, where $E_{\mathrm{dark}}(x)$ is the shells' dark-manifold energy. By contrast, varying $M_{\mathrm{BH}}$ at fixed physical bare shell masses $(m_1, m_2)$ lets both $\alpha_0$ and $x$ adjust with $M_{\mathrm{BH}}$ and obeys the first law $\partial M_{\mathrm{ADM}}/\partial M_{\mathrm{BH}} = \alpha_0$. Because $\alpha_0$ stays constant along the dark manifold, leading $\Ord(G)$ dephasing cancels (leaving $\Ord(G^2)$), whereas the Newtonian slope $R_2/R_1$ leaves an $\Ord(1)$ fraction of the $\Ord(G)$ redshift uncanceled.

For quantized shells at $1\,\mathrm{m}, 1\,\mathrm{s}, 1\,\mathrm{eV}$ (Table~\ref{tab:quantum_floors}), free quantum shells cut loss by $3.8\times 10^{14}\times$ relative to \mbox{fixed-$r$}, while the causal ZPF plateau~\eqref{eq:zpf_floor} sits $3.9\times 10^{31}\times$ below \mbox{fixed-$r$} ($1.6\times 10^{22}\times$ at steel sound speed). For matched materials ($c_{s,1} = c_{s,2} = c_s$), Eq.~\eqref{eq:zpf_floor} crosses onto secular 1PN plus elastic monopole polarization growth $\gamma_{\mathrm{eff}} G^2\Delta E_S^3 T/(2R_1 R_2)$ at
\begin{equation}
  T_{\mathrm{cross}} = \frac{3 R_1 R_2}{2^{4/3} c_s^2 \gamma_{\mathrm{eff}} G^{2/3} \Delta E_S (R_2 - R_1)^{2/3}},
  \qquad
  \gamma_{\mathrm{eff}} = \frac{1}{2} + \frac{\kappa_{\mathrm{el}}}{4c_s^2}.
  \label{eq:app_tcross}
\end{equation}
Equation~\eqref{eq:zpf_floor} and Table~\ref{tab:quantum_floors} evaluate this floor at mass-positivity margin $\lambda \equiv m_{a,0}/\sigma_{E,a} = 2$ and peak $\sin^2(\omega_a T/2) = 1$ for fluid membranes ($\kappa_{\mathrm{el}} = 1/2$). Fixed-stiffness solids ($\kappa_{\mathrm{el}} = 1$, $\omega_a(m_a) = \omega_{a,0}\sqrt{m_{a,0}/m_a}$) multiply Eq.~\eqref{eq:zpf_floor} by $1.29\times$ at $\lambda = 2$, and smooth Gaussian packets multiply it by $1 + \frac{1}{2\lambda^2}$ ($1.125\times$ at $\lambda = 2$). Unequal causal speeds ($c_{s,2} < c_{s,1} \le 1$) alter the secular slope: setting $c_{s,2} = 1/2$ at $R_2 = 2R_1$, $c_{s,1} = 1$, and $\kappa_{\mathrm{el}} = 1$ cancels the $\Ord(G^2)$ secular coefficient to zero at a slightly higher ZPF plateau. A massive probe ($m_S > 0$) requires re-tuning the dark manifold to cancel the $m_S\Delta E_S^2$ cross-term, and entangling $(\hat{R}_1, \hat{R}_2)$ gives no parametric escape.

Four physical conditions delimit this quantized cavity regime. First, 1-loop dark-curve re-tuning must hold $\bra{0}\hat{\Phi}_{\mathrm{in}}\ket{0}$ constant across clock branches. Second, $\ell = 1$ Jeans stability against dipole collapse requires $c_s > \sqrt{G m_a / (3 R_a)}$. Third, perturbative shell-shell gravity shifts the ground-state exponent only at $\Ord(G M_a / R_2)$ with zero secular growth. Fourth, centering the probe at displacement $d \ll R_1$ suppresses off-center multipole back-reaction.

\subsection{Static Test Catalog, Worldline Inversions, and Curvature Checks}
\label{app:worldlines}

In Section~\ref{sec:warp_lemma}, with only $N = 3$ static clocks, one quadratic reference knob $\Xi_r$ can make the constraint separable as $g_3(E_3) = h_1(E_1) + h_2(E_2)$ (to $10^{-15}$), making two gravitating clocks appear uncoupled. This artifact vanishes for $N \ge 4$, any moving probe ($[\hat{x},\hat{H}_S] \ne 0$), or 1PN self-gravity $+\frac{G^2}{2}\sum_{i\ne j} E_i^2 E_j/r_{ij}^2$.

In Section~\ref{sec:yamabe}, within 3D Yamabe coupling, conformally flat slices ($\mathbb{R}^3$, $S^3$, Schwarzschild, and $K$-black-hole Brill-Lindquist slices for $K = 1\dots 5$) all sit at $\le 5.6\times 10^{-16}$. On $S^3$, the $+\frac{1}{8}R_\gamma$ curvature term is indispensable: $G^{\mathrm{Yam}}_{S^3} \propto 1/d_{\mathrm{chord}}$ hits $3.0\times 10^{-16}$, whereas $-\Delta_\gamma$ deviates by $0.21$. Localized quadrupole tidal shear scales linearly ($\mathrm{RMS}/\epsilon = 7.78\times 10^{-4}$), and flat oblate coordinates ($M = 0, a = 0.5$) remain blind at $2.1\times 10^{-16}$. In full 4D static GR, holding horizon mass $M_{\mathrm{BH}}$ fixed (matching irreducible mass through 1PN) mirrors holding electric charge $Q_{\mathrm{BH}} = 0$ in Copson-Linet electrostatics~\cite{Copson:1928,Linet:1976} and fixing central proper mass $M$ in 1PN EIH; on fixed-horizon binaries, static warped clocks detect $M_1 + M_2$ linearly.

In Section~\ref{sec:signature}'s pure-worldline inversion ($N_{\mathrm{obs}} = 15$, $v \in [0.45, 0.88]$, unknown global scale $s_0$), warm-started Lorentzian fits confirm local identifiability ($\max|\delta\gamma| = 1.6\times 10^{-13}$, projective residual $\mathrm{RMS} = 3.5\times 10^{-16}$), whereas cold random starts hit non-convex $1/b_{ij}$ pole traps ($4.9\%$
error). In the two-epoch fit ($N_{\mathrm{obs}} = 10$), fixing $s_0$ in the center-of-mass frame ($\sum_i \mathbf{v}_i = 0$) removes the Galilean boost ambiguity, while aligning the two epochs' rigid orientation (Procrustes frame) fixes the inter-epoch rotation, enabling a blind continuous fit over $\kappa_{\mathrm{sig}} = 1/c^2$ ($\mathrm{RMS} = 4.1\times 10^{-16}$). Ablations show that dropping $\hat{\alpha}^{(0)}$ in Eq.~\eqref{eq:warp_exact} degrades recovery by $12.7\%$
for unwarped clocks ($86\%$
to $97\%$
for warped clocks), while mismatched background points break invariance by $84.3\%$
overall.

In Section~\ref{sec:weyl}, null tests on $N = 16$ cubic-warped moving clocks vanish to machine zero for flat Minkowski space ($6.35\times 10^{-16}$), an exact uniformly rotating frame ($7.15\times 10^{-16}$), and constant coordinate shear ($2.90\times 10^{-15}$). Vacuum plane gravitational waves (Petrov Type~N) scale linearly for moving clocks ($\mathrm{RMS}/\epsilon = 0.0976$), while static clocks vanish at $\Ord(\epsilon)$. Because 4D Einstein gravity is not Weyl-invariant, moving clocks also detect de~Sitter Ricci curvature with Hubble rate $H_{\mathrm{dS}}$ ($\mathrm{RMS}/H_{\mathrm{dS}}^2 \approx 0.119$ from holonomy alone, rising to $0.40$ with the static Green's function).

Expanding the Riemann-normal-coordinate Ambrose-Singer holonomy $\delta\gamma_{ij}^{\mathrm{PT,RNC}}$ in Eq.~\eqref{eq:pt_holonomy} (the curvature-induced rotation generated by parallel transport around closed loops) separates magnetic Weyl curvature $B_{ab} \equiv \frac{1}{2}\epsilon_{acd} R^{cd}{}_{0b}$ at $\Ord(v)$ from electric Weyl curvature $E_{ab} = C_{0a0b}$ at $\Ord(v^2)$:
\begin{equation}
  \delta\gamma_{ij}^{\mathrm{PT}}\Big|_{B} = +\frac{1}{2}\gamma_i\gamma_j(\mathbf{v}_i - \mathbf{v}_j)^T B(\mathbf{x}_i \times \mathbf{x}_j).
  \label{eq:app_weyl_B}
\end{equation}
For constant vacuum electric Weyl curvature $E_{ab}$, the static harmonic metric $ds^2 = -(1 + 2\Phi)dt^2 + (1 - 2\Phi)d\mathbf{y}^2$ with $\Phi = \frac{1}{2}E_{ab} y^a y^b$ satisfies
\begin{equation}
  N\sqrt{\gamma}\,\gamma^{ab} = (1 + \Phi)(1 - 3\Phi)(1 + 2\Phi)\delta^{ab} = \bigl(1 + \Ord(E^2)\bigr)\delta^{ab}.
  \label{eq:harm_check}
\end{equation}
The static 4D Green's-function denominator stays flat $1/r_{\mathrm{harm}}$ ($r_{\mathrm{harm}} = |\mathbf{y}_i - \mathbf{y}_j|$) through $\Ord(E)$, confirming why local static $E_{ab}$ enters static couplings at $\Ord(E^2)$ (Section~\ref{sec:yamabe}) and moving couplings linearly at $\Ord(v^2)$ via $\delta\gamma_{ij}^{\mathrm{PT}}$.

\subsection{Lattice Fermion Chain Sizes and Parameters}
\label{app:fermion}

In Section~\ref{sec:qft_modular}, the 1+1D massless Dirac fermion chain ($L = 1$) runs over $N_{\mathrm{sites}} = 24$ to $384$ for nested boosts and spacelike packets, $N_{\mathrm{sites}} = 24$ to $96$ for boundary-straddling packets in $i[K_2^{\mathrm{full}}, K_1^{\mathrm{full}}]$, and $N_{\mathrm{sites}} = 16$ to $256$ for the UV audit ($w = 0$ versus $w = 0.06L$) and reflecting York cavity check.

\FloatBarrier
{\small\raggedright
\bibliographystyle{unsrtnat}
\bibliography{references}
}

\end{document}